\DocumentMetadata{%
	lang=en-US,
	pdfstandard	= A-3u,
	pdfversion	= 1.7,
}

\documentclass[balance,nocopyright,upint,varvw,hyphenate,barcolor=Goldenrod3]{asmejour}

\allowdisplaybreaks

\usepackage{graphicx}
\usepackage{siunitx}
\usepackage{multirow}
\usepackage{xcolor}

\graphicspath{{./}}

\newcommand{\share}[1]{\textcolor{gray}{\scriptsize(#1)}}

\hypersetup{%
	pdfauthor={Ganesh Arivoli, Huzaifa Unjhawala, Adithya Jyothish Gopal, Radu Serban, Dan Negrut},
	pdftitle={GPU-Accelerated Linear Solvers for Implicit Multibody Dynamics},
	pdfkeywords={GPU, linear solvers, multibody dynamics, cuDSS, sparse direct, ANCF, Chrono},
	pdfsubject={GPU-accelerated sparse direct linear solvers for implicit multibody dynamics},
}

\JourName{Computational and Nonlinear Dynamics}

\begin{document}


\SetAuthorBlock{Ganesh Arivoli\CorrespondingAuthor}{%
	Department of Mechanical Engineering,\\
	University of Wisconsin--Madison,\\
	Madison, WI 53706 USA\\
	email: arivoli@wisc.edu\\
	ORCID: 0009-0004-9385-4271
}

\SetAuthorBlock{Huzaifa Unjhawala}{%
	Department of Mechanical Engineering,\\
	University of Wisconsin--Madison,\\
	Madison, WI 53706 USA\\
	email: unjhawala@wisc.edu
}

\SetAuthorBlock{Adithya Jyothish Gopal}{%
	Department of Computer Sciences,\\
	University of Wisconsin--Madison,\\
	Madison, WI 53706 USA\\
	email: jyothishgopa@wisc.edu
}

\SetAuthorBlock{Radu Serban}{%
	Department of Mechanical Engineering,\\
	University of Wisconsin--Madison,\\
	Madison, WI 53706 USA\\
	email: serban@wisc.edu
}

\SetAuthorBlock{Dan Negrut}{%
	Department of Mechanical Engineering,\\
	University of Wisconsin--Madison,\\
	Madison, WI 53706 USA\\
	email: negrut@wisc.edu
}

\title{GPU-Accelerated Linear Solvers for Implicit Multibody Dynamics}


\begin{abstract}
Implicit integration of flexible multibody systems requires the solution of a sparse linear system at every Newton iteration, and for models based on the absolute nodal coordinate formulation (ANCF), this solve dominates the cost of a time step. Because the sparsity pattern is fixed, a sparse direct solver can perform its analysis once and reuse it. We compare the GPU solver NVIDIA cuDSS with the CPU solver Intel oneMKL Pardiso on ANCF models in Project Chrono: a shell panel whose mesh is refined from 121 to 361K nodes (1.5K to 4.3M unknowns), and up to 100 replicated airless-tire test rigs, with up to 2.5M unknowns. In an offline benchmark, cuDSS on the GPU is faster than Pardiso on the CPU at every size tested. On the largest systems, the linear solve of a Newton iteration is \num{1.9} times faster on the panel, taking \qty{13.5}{\second} instead of \qty{25.7}{\second} at 4.3M unknowns (361K nodes), and \num{3.9} times faster on the rigs, taking \qty{0.10}{\second} instead of \qty{0.39}{\second} at 2.5M unknowns. In Chrono's integration loop, with only the linear solve on the GPU, the advantage is largest on the finest meshes: at 4.3M unknowns, the panel simulation runs \num{2.6} times faster when the analysis is repeated at every call, as Chrono does by default (\qty{77}{\second} instead of \qty{197}{\second} per time step on average), and \num{1.9} times faster when the analysis is performed once.
\end{abstract}

\date{}

\maketitle 


\section{Introduction}
\label{sec:intro}

Implicit time integration of flexible multibody dynamics (MBD) systems generates a sparse linear system at every Newton-Raphson iteration. The Absolute Nodal Coordinate Formulation (ANCF)~\cite{shabana2020}, used for flexible bodies that undergo large deformations, discretizes each body into finite elements whose nodal coordinates are positions and position gradients, so the system size scales with mesh resolution. In these systems, the linear solve dominates the cost of a time step~\cite{mikeANCF-implementationAspects2023,mikeANCF-comparison2023}, and since the cost of factorization grows superlinearly with size, it becomes the bottleneck as the mesh is refined. This motivates moving the linear solve to the graphics processing unit (GPU).

{\'S}wirydowicz et al.~\cite{swirydowicz2024GPUResident} showed that, on linear systems from power-grid interior-point optimization, a GPU sparse direct solver outperforms a tuned CPU solver when the sparsity pattern is fixed, so that the symbolic analysis is performed once and only the numeric refactorization and the triangular solves are repeated; an earlier benchmark of five GPU solver packages~\cite{Swirydowicz2022}, in which each system was factorized from scratch, found no meaningful acceleration. Implicit MBD satisfies this condition: an implicit integrator such as backward Euler or the Hilber-Hughes-Taylor (HHT) method~\cite{negrutHHT07} changes only the weights on the mass, damping, and stiffness terms, so the sparsity pattern, set by the mesh and the constraint topology, is the same across Newton iterations and time steps.

Earlier efforts to move the MBD linear solve onto the GPU relied on custom solvers. Serban et al.~\cite{serban2015} used a SPIKE-based banded preconditioner for the inner linear solve of a Newton-Krylov scheme, Li et al.~\cite{angRaduDanSIAM2017} factored banded blocks of the system concurrently on the device, and Jung and Bae~\cite{jungBae2018gpuImplicit} developed a GPU sparse direct solver for the Newton systems of implicit multibody integration and reported a speedup of the numeric factorization over the CPU. General-purpose sparse direct solvers such as SuperLU\_DIST~\cite{li2023superluDist} and STRUMPACK~\cite{ghysels2022multifrontal} have since added GPU factorization, but none of the packages in the benchmark of Ref.~\cite{Swirydowicz2022}, which included both, delivered significant GPU acceleration. NVIDIA cuDSS~\cite{nvidia_cudss_v1_0}, first released in 2023, has since been integrated into commercial simulation software such as COMSOL Multiphysics~\cite{comsol64cudss}. To our knowledge, cuDSS has not been evaluated on MBD systems.

In this work, we evaluate cuDSS against Intel oneMKL Pardiso~\cite{intel_onemkl_pardiso_2026_2} on linear systems from ANCF models in Project Chrono~\cite{chronoOverview2016}, first offline on matrices extracted from the simulation and then end to end, inside Chrono's implicit time-integration loop, with assembly and the rest of the simulation on the CPU. Offline, the problem size is varied along two axes: refinement of an ANCF shell panel, and replication of an ANCF airless-tire test rig, which spans two orders of magnitude in size. The contributions of this paper are twofold:
\begin{enumerate}
\item A comparison of the two solvers on systems of up to 4.3M unknowns from two ANCF
models, in speedup and absolute time, by phase, with solution accuracy and device memory.
\item An integration of cuDSS into Chrono's implicit time-integration loop, evaluated on the
shell panel for simulation speedup and time up to 4.3M unknowns.
\end{enumerate}

\section{Problem Formulation}
\label{sec:formulation}

The dynamics of a constrained multibody system are governed by the index-three differential-algebraic equations (DAEs)
\begin{equation}\label{eqn:eom}
\mathbf{M}(\mathbf{q})\,\ddot{\mathbf{q}} + \boldsymbol{\Phi}_\mathbf{q}^{T}(\mathbf{q})\,\boldsymbol{\lambda}
= \mathbf{F}(\mathbf{q},\dot{\mathbf{q}},t),
\qquad
\boldsymbol{\Phi}(\mathbf{q},t) = \mathbf{0},
\end{equation}
where $\mathbf{q}$ denotes the generalized coordinates, $\mathbf{M}$ the mass matrix, $\boldsymbol{\Phi}$ the bilateral constraints, with Jacobian $\boldsymbol{\Phi}_\mathbf{q}$, and $\boldsymbol{\lambda}$ the Lagrange multipliers. Discretizing Eq.~\eqref{eqn:eom} with an implicit integrator and linearizing about the current iterate yields, at every Newton-Raphson iteration, a linear system of saddle-point form
\begin{equation}\label{eqn:newton}
\begin{bmatrix}
\mathbf{H} & \boldsymbol{\Phi}_\mathbf{q}^{T}\\[2pt]
\boldsymbol{\Phi}_\mathbf{q} & \mathbf{0}
\end{bmatrix}
\begin{bmatrix}
\Delta\mathbf{v}\\[2pt] -\Delta\boldsymbol{\lambda}
\end{bmatrix}
=
\begin{bmatrix}
\mathbf{r}_\mathbf{v}\\[2pt] \mathbf{r}_{\mathrm{c}}
\end{bmatrix},
\end{equation}
in which $\mathbf{H}$ collects the mass, damping, and tangent stiffness contributions weighted by the integrator coefficients, and the right-hand side holds the momentum and constraint residuals.

Both solvers treat Eq.~\eqref{eqn:newton} as a general unsymmetric system, because $\mathbf{H}$ is symmetric only to round-off for the panel and differs from its transpose by up to about \qty{0.1}{\percent} of the largest entry for the tire, and both factor it with pivoting, because the zero diagonal block is not regularized.

For a single tire rig, the matrix has $n=\num{24687}$ unknowns, \num{23065} of them velocity-level, and \num{2095539} nonzeros, a density of $0.34\%$. The leading block $\mathbf{H}$ holds $99\%$ of the nonzeros, and the \num{1622} constraint rows are sparse, with about 7 nonzeros per row.

\section{Solvers and Experimental Setup}
\label{sec:setup}

\subsection{Test Cases}

\begin{figure}
\centering
\begin{minipage}[c]{0.48\linewidth}\centering
\includegraphics[width=\linewidth,alt={ANCF shell panel clamped along one edge, with a load on the free edge}]{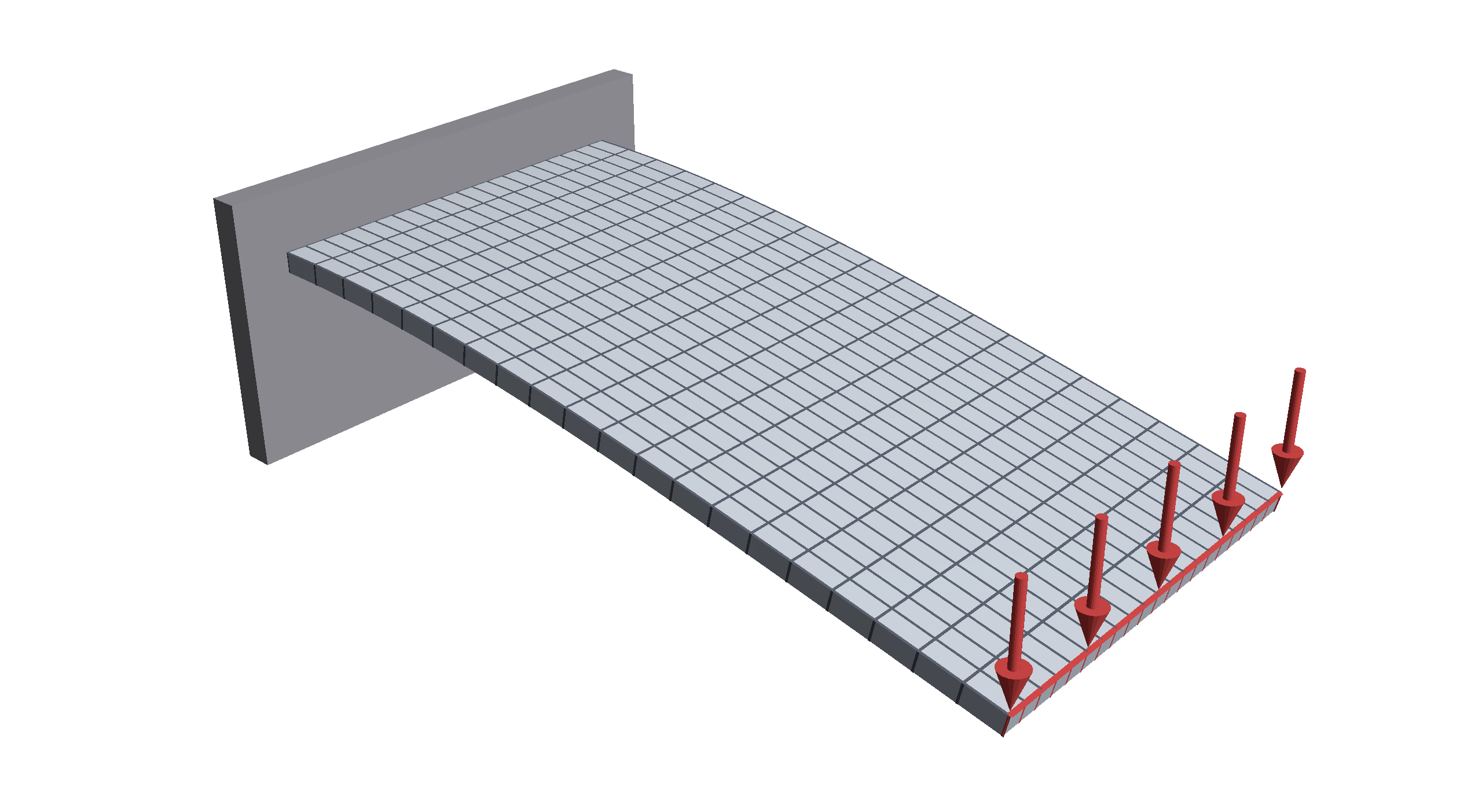}\\[2pt]
\small (a)
\end{minipage}\hfill
\begin{minipage}[c]{0.48\linewidth}\centering
\includegraphics[width=\linewidth,alt={ANCF airless tire on rigid terrain}]{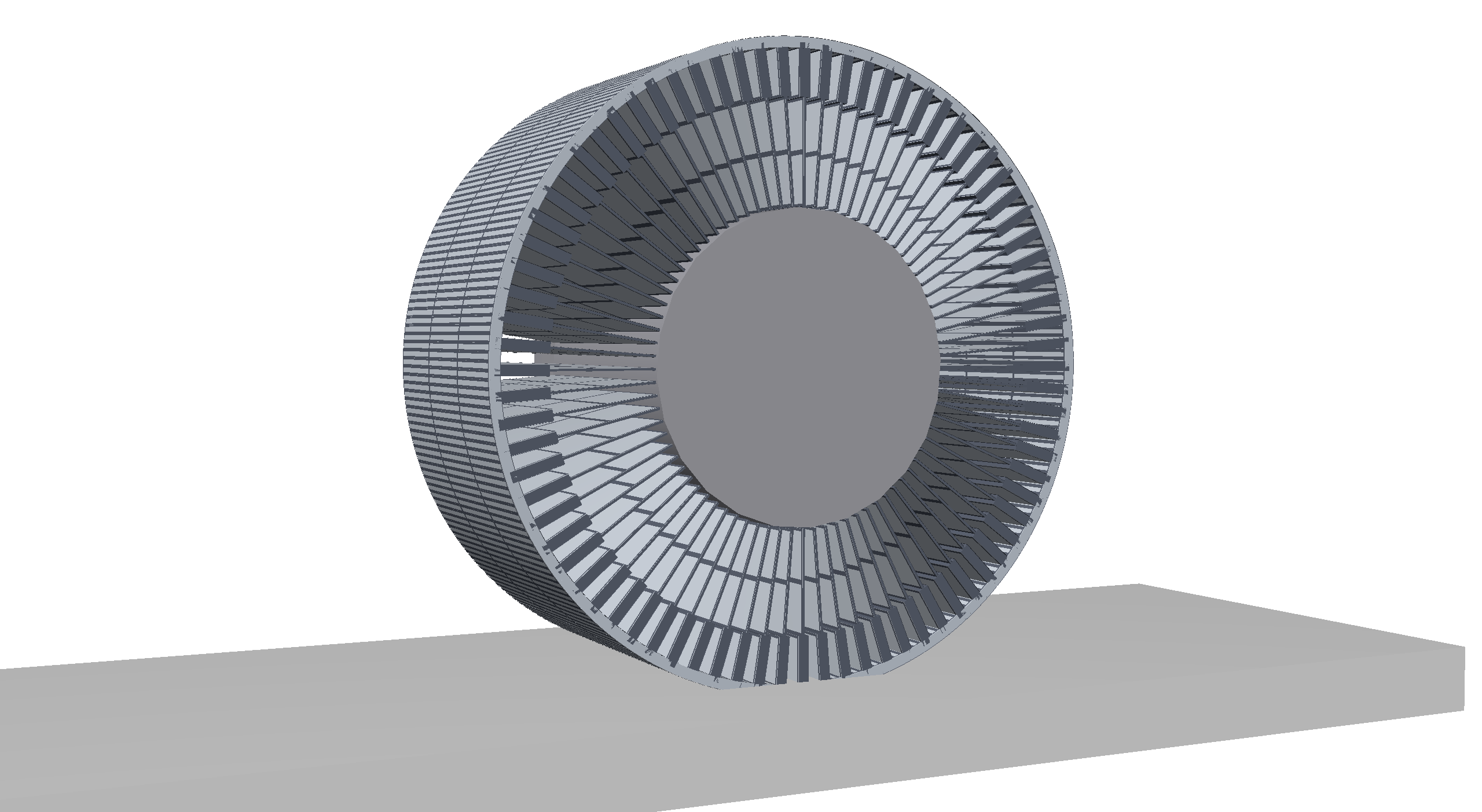}\\[2pt]
\small (b)
\end{minipage}
\caption{The two models: (a) the ANCF shell panel, used for the refinement axis; (b) the
ANCF tire test rig, used for the replication axis.}
\label{fig:models}
\end{figure}

Two models supply the test systems (Fig.~\ref{fig:models}). The first is a cantilevered shell panel, \qty{4}{\meter} by \qty{2}{\meter} and \qty{0.1}{\meter} thick, discretized with four-node ANCF shell elements with twelve coordinates per node and loaded by \qty{500}{\newton} distributed along its free edge; the opposite edge is attached to a ground body by position and slope constraints. The panel is integrated with backward Euler at a step of \qty{5e-4}{\second}, with internal forces computed by continuous integration, and the system of the first Newton iteration of the fourth step is extracted.

The second model is an airless tire with 80 spokes, a rim radius of \qty{0.225}{\meter}, and a width of \qty{0.4}{\meter}, built from the same shell elements; the outer ring and the spokes have three elements across the width, and each spoke three along its length, giving \num{1920} nodes per tire. A test rig drives the tire at \qty{0.5}{\meter\per\second} over rigid terrain, with penalty contact that adds no unknowns to Eq.~\eqref{eqn:newton}. The hub nodes are attached to the rim by position and slope constraints, which, together with the joints of the rig, form the constraint block. The rig is integrated with HHT at a step of \qty{5e-4}{\second}, and the system of the first Newton iteration at $t=\qty{0.1}{\second}$ is extracted.

Problem size is varied along two axes (Table~\ref{tab:phases}): refinement of the panel from $10\times10$ to $600\times600$ elements, which gives eleven systems with 121 to 361K nodes and 1.5K to 4.3M unknowns, and replication of the whole tire rig from 1 to 100 rigs, which leaves each block of the matrix unchanged because the replicas do not interact; the largest replicated system has 192K nodes, 2.5M unknowns, and 210M nonzeros.

\begin{table*}[t]
\caption{Test systems and phase breakdown of the linear solve, in milliseconds (medians,
Sec.~\ref{sec:metrics}). Nodes are ANCF nodes; $n$ is the dimension of the Newton system,
Lagrange multipliers included. The cold-start speedup is taken over the total time, the
steady-state speedup over factorization plus solve. Gray numbers give each phase's share of
the cold-start solve, in percent. Figure~\ref{fig:offline} also includes the $20\times20$,
$30\times30$, $40\times40$, $70\times70$, and $140\times140$ panels and 2, 8, and 25 rigs.}
\label{tab:phases}
\centering{%
\tagpdfsetup{table/header-rows={1}}%
\small
\setlength{\tabcolsep}{3.5pt}%
\begin{tabular}{l r r r r r r r r r r r r}
\toprule
& & & \multicolumn{4}{c}{Pardiso} & \multicolumn{4}{c}{cuDSS} & \multicolumn{2}{c}{Speedup} \\
\cmidrule(lr){4-7}\cmidrule(lr){8-11}\cmidrule(lr){12-13}
Case & Nodes & $n$ & Anl. & Fac. & Sol. & Total & Anl. & Fac. & Sol. & Total & Cold & Stdy. \\
\midrule
\multicolumn{13}{l}{\emph{Mesh refinement (shell panel)}}\\
$10\times10$ & \num{121} & \num{1507} & 9.41 \share{70} & 3.80 \share{28} & 0.28 \share{2} & 13.5 & 9.49 \share{85} & 1.45 \share{13} & 0.23 \share{2} & 11.2 & 1.21 & 2.43 \\
$50\times50$ & \num{2601} & \num{31467} & 127.0 \share{75} & 39.7 \share{23} & 3.07 \share{2} & 169.8 & 42.3 \share{65} & 21.6 \share{33} & 0.88 \share{1} & 64.8 & 2.62 & 1.90 \\
$100\times100$ & \num{10201} & \num{122917} & 404.6 \share{71} & 156.9 \share{27} & 9.50 \share{2} & 571.0 & 112.8 \share{53} & 99.3 \share{46} & 1.60 \share{1} & 213.7 & 2.67 & 1.65 \\
$200\times200$ & \num{40401} & \num{485817} & 1548 \share{63} & 874.2 \share{36} & 37.6 \share{2} & 2460 & 361.0 \share{37} & 608.0 \share{62} & 3.89 \share{<1} & 972.9 & 2.53 & 1.49 \\
$400\times400$ & \num{160801} & \num{1931617} & 6030 \share{50} & 5941 \share{49} & 157.5 \share{1} & 12128 & 1460 \share{26} & 4180 \share{74} & 14.2 \share{<1} & 5654 & 2.15 & 1.45 \\
$600\times600$ & \num{361201} & \num{4337417} & 15679 \share{38} & 25256 \share{61} & 464.2 \share{1} & 41400 & 3273 \share{20} & 13425 \share{80} & 32.9 \share{<1} & 16731 & 2.47 & 1.91 \\
\midrule
\multicolumn{13}{l}{\emph{Rig replication (tire)}}\\
1 rig & \num{1920} & \num{24687} & 98.6 \share{92} & 7.85 \share{7} & 1.03 \share{1} & 107.4 & 34.1 \share{91} & 3.10 \share{8} & 0.40 \share{1} & 37.6 & 2.86 & 2.54 \\
4 rigs & \num{7680} & \num{98748} & 333.3 \share{94} & 17.2 \share{5} & 3.49 \share{1} & 354.0 & 88.7 \share{93} & 6.02 \share{6} & 0.50 \share{1} & 95.2 & 3.72 & 3.17 \\
10 rigs & \num{19200} & \num{246870} & 827.1 \share{94} & 41.4 \share{5} & 7.69 \share{1} & 876.2 & 213.6 \share{94} & 12.2 \share{5} & 0.75 \share{<1} & 226.5 & 3.87 & 3.79 \\
50 rigs & \num{96000} & \num{1234350} & 4124 \share{94} & 212.7 \share{5} & 35.1 \share{1} & 4372 & 1094 \share{96} & 48.0 \share{4} & 1.92 \share{<1} & 1144 & 3.82 & 4.97 \\
100 rigs & \num{192000} & \num{2468700} & 8946 \share{96} & 324.7 \share{3} & 66.0 \share{1} & 9337 & 2448 \share{96} & 97.7 \share{4} & 3.65 \share{<1} & 2550 & 3.66 & 3.85 \\
\bottomrule
\end{tabular}
}%
\end{table*}

\subsection{Solvers}

Two sparse direct solvers are compared, both in double precision. Intel oneMKL Pardiso~\cite{intel_onemkl_pardiso_2026_2}, version 2026.2, is the CPU baseline. It runs on 16 or 32 threads (32 is the number of cores), whichever is faster for each case: 32 for every offline system, and 16 or 32 for each grid of the end-to-end study. It uses matching and scaling~\cite{DuKo2001,schenk2004solving} (a row permutation and scaling that move large entries onto the diagonal), its default for unsymmetric matrices. NVIDIA cuDSS~\cite{nvidia_cudss_v1_0}, version 1.0.0, is the GPU solver under evaluation. In both studies, cuDSS runs without matching and with a pivot perturbation threshold of \num{1e-8}. Iterative refinement is disabled in cuDSS, and Pardiso performs it only when it perturbs pivots, which did not occur in any offline run. The hybrid memory and hybrid execution modes of cuDSS are disabled, so the full factorization must fit in device memory. Both solvers proceed in three phases: an analysis, a numeric factorization, and a triangular solve; the analysis is reported separately throughout.

All measurements are taken on a single workstation with an NVIDIA RTX PRO 6000 Blackwell Max-Q GPU (\qty{96}{\giga\byte} of device memory), an AMD Ryzen Threadripper PRO 7975WX CPU (32 cores), and \qty{384}{\giga\byte} of host memory, running Ubuntu 24.04 with CUDA 13.2, NVIDIA driver 595.71, and Project Chrono 10.0.

For the end-to-end study, cuDSS is integrated into Chrono as a direct linear solver with the same interface as the existing Pardiso module, so only the linear solve runs on the GPU: each call transfers the matrix to the device and the solution back, and when the analysis is reused, only the matrix values are sent after the first call. The panel is simulated at thirteen grids from $10\times10$ to $600\times600$ for ten backward Euler steps, with the tip load removed after five, and the analysis is performed either at every Newton iteration, as Chrono's integrator does by default, or only on the first call, a modification added here. In this study, Pardiso runs on 16 threads at $10\times10$ to $40\times40$ and $500\times500$ with the analysis at every call and at $10\times10$ to $30\times30$ with it performed once, and on 32 threads at the other grids. Chrono's assembly runs on the same number of threads as Pardiso in the Pardiso runs and on 16 threads in the cuDSS runs, and takes nearly the same time with either solver.

\subsection{Evaluation Metrics}
\label{sec:metrics}

Solver speed is reported as wall-clock time, in total and by phase, measured with the host clock for Pardiso and with CUDA events for cuDSS. In the offline study, the matrix is copied to the device before timing begins, so cuDSS timings exclude host-device transfer, which Sec.~\ref{sec:endtoend} measures. Offline values are medians over five runs. Relative performance is the ratio $t_{\mathrm{Pardiso}}/t_{\mathrm{cuDSS}}$ in two forms: the \emph{cold-start} speedup compares the total cost of a first solve, analysis included, and the \emph{steady-state} speedup compares factorization plus triangular solve, the cost of the linear solve in a Newton iteration once the analysis is reused.

Accuracy is reported as the relative backward error
\begin{equation}\label{eqn:rbe}
\mathrm{RBE} = \frac{\lVert \mathbf{A}\mathbf{x}-\mathbf{b}\rVert_2}
{\lVert \mathbf{A}\rVert_F \, \lVert \mathbf{x}\rVert_2 + \lVert \mathbf{b}\rVert_2},
\end{equation}
and memory as the peak device memory that cuDSS estimates after its analysis.

\section{Results and Discussion}
\label{sec:results}

\subsection{Offline Benchmark}

\begin{figure}[t]
\centering
\includegraphics[width=\linewidth,alt={Speedup against system dimension for the shell panel and the tire rigs}]{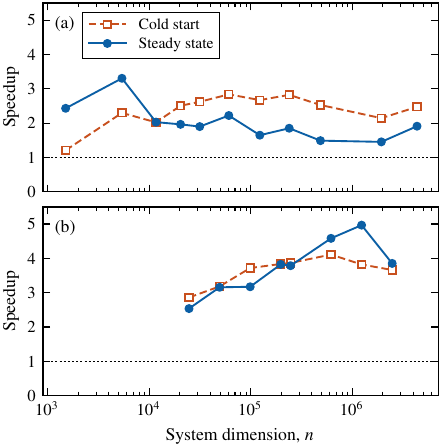}
\caption{Speedup $t_{\mathrm{Pardiso}}/t_{\mathrm{cuDSS}}$ against system dimension, on a cold
start (open squares, dashed) and at steady state (filled circles, solid), as defined in
Sec.~\ref{sec:metrics}: (a) mesh refinement of the shell panel; (b) replication of the tire rig.}
\label{fig:offline}
\end{figure}

Across all the problem sizes we tested, we found that cuDSS consistently outperforms Pardiso, both when the analysis is reused and when it is included in the timing (Fig.~\ref{fig:offline}; Table~\ref{tab:phases}). For the panel, the steady-state speedup lies between \num{1.5} and \num{3.3} and is \num{1.9} at the largest size, while for the replicated rigs it increases from \num{2.5} for one rig to \num{5.0} for 50 rigs and is \num{3.9} for 100; with the analysis included, the speedups are \num{1.2} to \num{2.8} and \num{2.9} to \num{4.1}. In absolute terms, the linear solve of a Newton iteration on the largest panel, with 361K nodes and 4.3M unknowns, takes \qty{13.5}{\second} with cuDSS compared with \qty{25.7}{\second} with Pardiso, after a one-time analysis of \qty{3.3}{\second} and \qty{15.7}{\second}, respectively; on 100 rigs, with 192K nodes and 2.5M unknowns, it takes \qty{0.10}{\second} compared with \qty{0.39}{\second}.

How each phase scales with problem size explains these trends (Table~\ref{tab:phases}). On the panel, analysis grows roughly linearly with $n$ for both solvers, whereas factorization grows faster, approximately as $n^{1.5}$ for Pardiso and $n^{1.4}$ for cuDSS between the $200\times200$ and $600\times600$ panels; the triangular solve grows as $n^{1.1}$ and $n^{1.0}$, respectively, and takes at most about \qty{2}{\percent} of the total. Factorization therefore becomes the dominant phase as the mesh is refined, reaching \qty{61}{\percent} of the cold-start time of Pardiso and \qty{80}{\percent} of that of cuDSS at $600\times600$, and because it grows more slowly with cuDSS, the steady-state speedup rises from \num{1.5} at $200\times200$ and $400\times400$ to \num{1.9} at $600\times600$. On the rigs, the Pardiso analysis grows nearly linearly with the number of rigs and its factorization and solve as $n^{0.8}$ and $n^{0.9}$, whereas the cuDSS factorization and solve grow more slowly, as $n^{0.75}$ and $n^{0.5}$, so the speedup increases up to 50 rigs and then falls. Because analysis accounts for more than \qty{90}{\percent} of the first solve on the rigs for both solvers, each subsequent solve costs only a small fraction of the first once the analysis is reused.

The speedup comes without a loss of usable accuracy. On the panel, the relative backward errors, Eq.~\eqref{eqn:rbe}, lie between \num{2.2e-20} and \num{4.8e-17} for cuDSS and between \num{6.0e-20} and \num{6.7e-19} for Pardiso; on the rigs, those of cuDSS do not exceed \num{1.3e-12}. Finally, the peak device memory estimated by cuDSS reaches \qty{46}{\giga\byte} for the largest panel, well within the \qty{96}{\giga\byte} available on the card.

\subsection{End-to-End Integration}
\label{sec:endtoend}

\begin{table}[t]
\caption{End-to-end simulation of the shell panel, wall time in seconds: backward Euler,
ten steps, 20 to 32 solver calls per run, with the analysis at every call and on the first
call only. Speedups are Pardiso over cuDSS. Medians over ten runs up to the
$70\times70$ panel and three for the larger ones; Fig.~\ref{fig:endtoend} shows all thirteen grids.}
\label{tab:endtoend}
\centering{%
\tagpdfsetup{table/header-rows={1}}%
\small
\setlength{\tabcolsep}{3pt}%
\begin{tabular}{l r r r r r r r}
\toprule
& & \multicolumn{3}{c}{Analysis every call} & \multicolumn{3}{c}{Analysis once} \\
\cmidrule(lr){3-5}\cmidrule(lr){6-8}
Panel & Nodes & P & C & Spd. & P & C & Spd. \\
\midrule
$10\times10$ & \num{121} & 0.26 & 0.27 & 0.95 & 0.13 & 0.11 & 1.25 \\
$50\times50$ & \num{2601} & 4.51 & 2.93 & 1.54 & 2.55 & 2.27 & 1.12 \\
$100\times100$ & \num{10201} & 18.2 & 11.4 & 1.60 & 11.1 & 9.70 & 1.15 \\
$200\times200$ & \num{40401} & 75.2 & 50.0 & 1.51 & 49.5 & 42.0 & 1.18 \\
$400\times400$ & \num{160801} & 436.3 & 269.5 & 1.62 & 367.3 & 245.9 & 1.49 \\
$600\times600$ & \num{361201} & 1970 & 772.4 & 2.55 & 1328 & 685.8 & 1.94 \\
\bottomrule
\end{tabular}
}%
\end{table}

\begin{figure}[t]
\centering
\includegraphics[width=\linewidth,alt={End-to-end speedup and share of the time step outside the
linear solver against system dimension}]{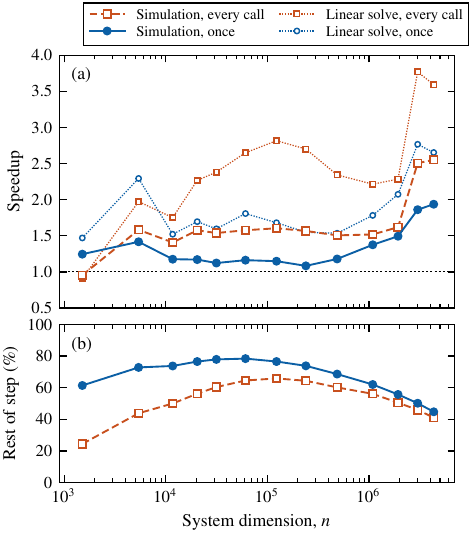}
\caption{End-to-end results on the shell panel, with the analysis at every call (open
squares, dashed) and performed once (filled circles, solid). (a) Speedup
$t_{\mathrm{Pardiso}}/t_{\mathrm{cuDSS}}$ of the simulation (large markers) and of the
linear solve alone (small markers, dotted) against system dimension. (b) Share of the cuDSS
simulation time spent outside the linear solver, mainly in assembly.}
\label{fig:endtoend}
\end{figure}

Running the full simulation, we observed that cuDSS shortens the simulation time at every grid except the smallest one with the analysis at every call, and that the gain is largest on the finest meshes (Table~\ref{tab:endtoend}, Fig.~\ref{fig:endtoend}a). With the analysis at every call, the speedup is \num{1.4}--\num{1.6} on the panels from $20\times20$ to $400\times400$ and \num{2.5}--\num{2.6} at $500\times500$ and $600\times600$; with the analysis performed once, it is \num{1.1}--\num{1.4} up to $200\times200$, \num{1.4}--\num{1.5} at $300\times300$ and $400\times400$, and \num{1.9} at $500\times500$ and $600\times600$. On the largest panel, with 361K nodes, a time step takes, on average, \qty{77}{\second} with cuDSS instead of \qty{197}{\second} with Pardiso when the analysis is repeated, and \qty{69}{\second} instead of \qty{133}{\second} when it is reused; on the $200\times200$ panel, with 40K nodes, it takes \qty{5.0}{\second} instead of \qty{7.5}{\second} when the analysis is repeated. The linear solve alone is faster by up to \num{3.8} and \num{2.8} times in the two configurations.

The breakdown of the simulation time explains why the end-to-end gain is smaller than that of the solve (Fig.~\ref{fig:endtoend}b). Assembly and the rest of the time step run on the CPU and take nearly the same time with either solver, so they bound the overall speedup. With Pardiso, the linear solve dominates the simulation, taking \qty{61}{\percent} of the time at $50\times50$ and \qty{83}{\percent} at $600\times600$ with the analysis at every call. With cuDSS, the solve takes only \qty{40}{\percent} and \qty{59}{\percent} of a shorter simulation, and the remainder is spent outside the solver. Because the solve grows faster than assembly as the mesh is refined, its share increases on the larger panels for both solvers, and the overall speedup approaches that of the solve on the largest panels.

Within the cuDSS solve, the balance between the phases shifts with size as in the offline study. At $50\times50$ with the analysis at every call, analysis takes \qty{23}{\percent} of the simulation time and factorization \qty{15}{\percent}; at $600\times600$, analysis drops to \qty{9}{\percent} while factorization rises to \qty{49}{\percent}. Performing the analysis only once removes nearly all of its cost, leaving it at about \qty{1}{\percent} of the cuDSS simulation, and shortens the simulation at $600\times600$ by \qty{11}{\percent} with cuDSS and by \qty{33}{\percent} with Pardiso, whose analysis is more expensive. As a result, performing the analysis once lowers the speedup on every panel in Table~\ref{tab:endtoend} except the smallest.

Moving the solve to the GPU adds little data-movement cost. Host-device transfers of the matrix and of the right-hand side and solution vectors take \qty{0.6}{\percent} to \qty{1.5}{\percent} of the cuDSS simulation time at every size; at $600\times600$, the matrix copy takes \qty{215}{\milli\second} per call when the index arrays are sent and \qty{143}{\milli\second} when only the values are, about \qty{26}{\giga\byte\per\second}. The two solvers give the same result to the precision checked: the averaged tip position after ten steps agrees to all six reported digits, and the absolute residual norm $\lVert\mathbf{b}-\mathbf{A}\mathbf{x}\rVert_2$ of every linear solve is below \num{1e-12}.

\section{Conclusions and Future Work}
\label{sec:conclusions}

We compared NVIDIA cuDSS on the GPU with oneMKL Pardiso on the CPU on the Newton systems of implicit multibody dynamics from two ANCF models, and in the offline benchmark cuDSS was faster at every size tested, with or without reuse of the analysis; with reuse, the linear solve of a Newton iteration is \num{1.9} times faster on a single panel with 4.3M unknowns and \num{3.9} times faster on 100 replicated tire rigs. On the largest panels, the speedup increases with size, from \num{1.5} to \num{1.9}, because factorization dominates these systems and grows more slowly with cuDSS. In Chrono's integration loop, the simulation runs up to \num{2.6} times faster with the analysis repeated at every call and up to \num{1.9} times faster with it performed once, less than the solve alone, because assembly remains on the CPU; host-device transfers cost little, and the tip position after ten steps agrees with that obtained with Pardiso to all six reported digits.

These results are limited to smooth contact, where the constraint set is fixed. The end-to-end study uses backward Euler and the shell panel only. Further work should compare GPU iterative solvers, such as preconditioned Krylov methods, with the direct solvers studied here, measure the effect of reusing one factorization across several Newton iterations, test whether a symmetric factorization reduces cost and fill, evaluate the hybrid memory mode of cuDSS for systems that exceed device memory, and extend the study to problems whose constraint set, and therefore sparsity pattern, changes during the simulation.

\raggedbottom
\section*{Funding Data}
This work was supported by the National Science Foundation under grant CMMI-2153855.

\section*{Conflict of Interest}
The authors declare no conflicts of interest.

\section*{Data Availability Statement}
The benchmark code and scripts for all problem sizes are openly available at \url{https://github.com/uwsbel/GPU-Linear-Systems}.

\section*{Declaration of AI Use}
The authors used Claude (Anthropic) to copy-edit an earlier draft, and Claude and Codex (OpenAI) to review the manuscript before submission. The authors wrote the technical content, checked every suggested change, and take full responsibility for the article.


\bibliographystyle{asmejour}   

\bibliography{references}



\end{document}